\documentclass{moriond}

\def\be{\begin{equation}}
\def\ee{\end{equation}}
\def\bea{\begin{eqnarray}}
\usepackage{graphicx}
\usepackage{wrapfig}
\def\eea{\end{eqnarray}}

\newcommand{\Photo}{}
\usepackage{wrapfig}
\begin{document}
\vspace*{4cm}
\title{The impact of synthetic filters on ZTF SN Ia light-curves}

\author{C. Barjou-Delayre$^1$, P. Rosnet$^1$}
\address{$^1$Universit\'e Clermont Auvergne, CNRS/IN2P3, LPCA,\\
Clermont-Ferrand, France}

\maketitle
\abstracts{Historically, Type Ia Supernovae (SNe~Ia) are cornerstone of modern cosmology because they are standardizable candles used to derive precise distances from their light-curves. The high statics of current and future surveys will allow to derive precision cosmology. To reach this goal, a good photometry of the observations is required in which the used of synthetic filters is recommended to be more realistic, which is a work in progress in Zwicky Transient Facility (ZTF), a unique survey of low redshift SNe~Ia.}

\section{The second SNe~Ia data release of ZTF}

In the past, SNe~Ia cosmological sample resulted from different surveys especially at low redshift. This is changing thanks to ZTF which is a survey of the Northern sky begun in 2018 using Samuel Oschin telescope (P48) based at  Mount Palomar Observatory in California. The second data release contains 3628 spectroscopically confirmed SNe~Ia mostly at a redshift below 0.2. The camera contains three filters: r, g, i, which are register in sncosmo (python library for supernovae cosmology analysis) with their transmission measured at normal incidence light and with a mean quantum efficiency. These filters, which we'll call default filters, were computed as a frist order approximation and may introduction a bias in results, so knowledge of the behavior of the filters is needed to derive light-curve parameters.

\begin{wrapfigure}{r}{0.48\textwidth}
    \includegraphics[width=0.49\textwidth,trim={0 0 0 0}]{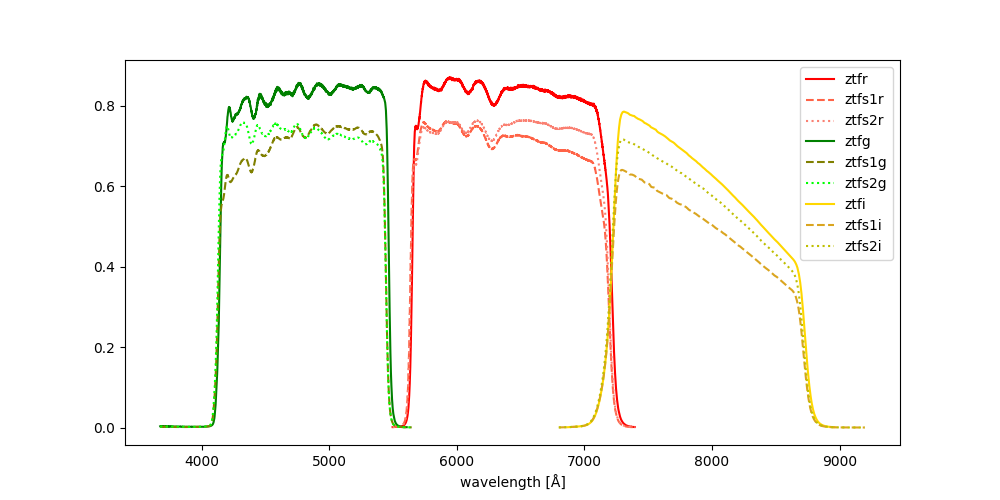}
  \caption{Illustration of the different bands, with default filters in solid lines (ztf:r, ztf:g, ztf:i) compared to synthetic filters, dashed lines are for the single coating CCDs (ztf1:r,g,i) while dotted lines are for double coating CCDs (ztf2:r,g,i).}
\end{wrapfigure}

\section{Synthetics filters}

To build realistic filters for precise photometry we take into account all the optics of the ZTF telescope \cite{Bl} \cite{Gh} (aspheric trim plate at the telescope entrance, the reflectivity of P48 mirror, the transmission of each filter and the ZTF field corrector lenses) that reduces the transmission of each filter. The budget transmission is lower for synthetic filters, see Figure 1, compare to default filters. Moreover, a shift for each filter appears, which is due to the real angle of incidence of the light ($\approx 8.8$ \textdegree) on ZTF camera. Furthermore, the camera contains two types of CCD, the single coating, named ztf1, and double coating named ztf2, leading to a different quantum efficiency, resulting in two types of synthetic filter for each band: ztfg1, ztfg2, ztfr1, ztfr2, ztfi1, ztfi2. After all these details have been taken into account, the synthetic filters are added to sncosmo to build news SNe Ia light-curve with SALT2 model.

\section{Result and conclusion}
The new light-curve modeling with synthetic filters between a phase ($\phi$) of -10 to 40 shows a minor differences as awaited between the model build with default filters and the model build by synthetic filters. In the red band, the difference between single (double) coating and default filters is 0.6\% (0.5\%) on average. Respectively in g and i band for the single (double) coating, the difference is 0.7\% (1\%) and 0.7\% (0.7\%). To see the overall difference between the filters for the whole survey in the same figure, we produce pulls shown in Figure 2. The pull distribution is similar between the two panels, but we can observe an improvement in the median residual at some phases with synthetic filters, for example near to the max phase ($\phi \in [5,7]$) or at the second bound phase ($\phi \in [20,24]$). The difference is tiny and difficult to quantify only with this approach. Knowing that the synthetic filters modify the value of light-curve parameters, and knowing the Tripp’s relation, all these variations will have an impact on the distance modulus. The dispersion of the distance modulus difference is about 0.012, which means that the impact of the synthetic filters is about 1\%.

To conclude, we observed a difference between the default filters input to sncosmo and the synthetic filters, as shown by the gap between models in light-curves and the differences in the median markers in the pulls. 
The residuals of the distance modulus indicate a difference of the order of 1\%, which mean using default filters create a bias in distance modulus. This result shows the importance of using realistic filters to derive distance modulus from SNIe Ia light-curves for precision cosmology.

\begin{figure}[h]
  \centering
  \includegraphics[width=\linewidth]{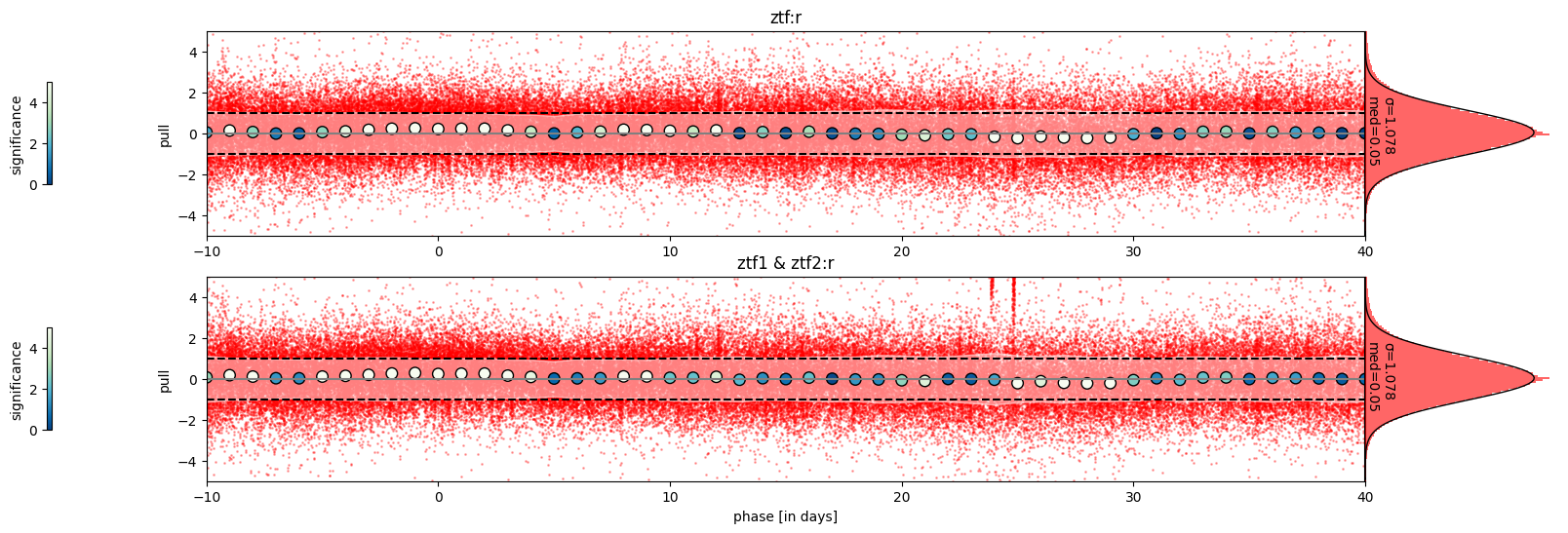}
  \caption{Pull$=(data-model)/error$  \protect\cite{MR} as a function of phase (day of the observation minus day of peak brightness) for the red band. The top panel is the pull for the default filter (ztf:r) and the bottom for the synthetic filter (single ztfs1:r and double coating ztfs2:r). The small dots represent the pull for each observation, meanwhile blue to white markers are the median pull per bin. They are colored according to their deviation from zero (see the color map on the left). The red light band shows the normalized median absolute deviation (nMAD). The dot black horizontal lines are a 1 $\sigma$ reference. The pull distribution is shown as a histogram accompanied of the standard deviation ($\sigma$) and the median (med) of the Gaussian representation in black.}
  \label{fig:lcexamples}
\end{figure}

\end{document}